\documentclass[aps,prl,reprint,amsmath,amssymb,superscriptaddress]{revtex4-2}
\usepackage{mathrsfs,xcolor}
\usepackage[hidelinks]{hyperref}
\newcommand{\Kom}{\operatorname{Komar}}
\begin{document}
\title{A relative Smarr identity for asymptotically locally anti-de Sitter spacetimes}
\author{Piotr T. Chru\'sciel}
\affiliation{Beijing Institute of Mathematical Sciences, Huairou}
\affiliation{Center for Theoretical Physics of the Polish Academy of Sciences, Warsaw}
\begin{abstract}
We derive a relative Smarr identity for vacuum Einstein metrics with a common conformal boundary metric and a Killing symmetry. 
The identity applies to general conformal boundary geometries, requires no preferred stationary frame, and allows for degenerate Killing horizons.
 For a nondegenerate horizon the relative volume determines the relative free energy divided by temperature as a normalisation-independent ratio, hence a relative geometric invariant; along families with fixed generator, cosmological constant and boundary data, its derivatives determine the entropy and heat capacity. For static configurations admitting smooth Euclidean sections, we  show that the relative volume determines the difference of the renormalised Euclidean gravitational actions.
\end{abstract}

\maketitle

Smarr identities tie apparently unrelated geometric invariants of stationary black holes, providing useful nontrivial information {about their geometry}.
First observed by Smarr~\cite{Smarr} as a property of the Kerr--Newman black holes, they have been shown to hold for several classes of solutions~\cite{BCH}.
 {The underlying Komar identities enter the nonexistence arguments} for regular stationary asymptotically flat vacuum solutions~\cite{ChStationary}: in the absence of inner boundaries the Komar mass vanishes, and one can invoke positive mass rigidity under its usual hypotheses~{\cite{HerzlichPET,GallowayLee,LLU,HKK}}. 
In supergravity, additional topological terms in the Smarr identity explain how smooth horizonless solutions can evade such arguments~\cite{GW}.
In the presence of a negative cosmological constant, Smarr identities have been used to calculate thermodynamic volumes~\cite{KRT} and to motivate geometric inequalities~\cite{CGKP}.
A rather different application, for planar black holes in Einstein--Maxwell--dilaton theories, is the relation between a scaling Smarr identity and saturation of the shear-viscosity bound~\cite{LLP}. 
For asymptotically locally anti-de Sitter Einstein metrics,
the renormalised action is closely related to the
renormalised volume~\cite{AndersonVolume,AAAO}. The relation between Euclidean gravitational actions
and thermodynamic potentials~\cite{GH}
has played a central role in the analysis of black hole
phase transitions~\cite{HP}.

Here we show that a relative Smarr identity holds for pairs of asymptotically locally anti-de Sitter Einstein metrics with a common boundary geometry and a common Killing symmetry.
Namely, in spacetime dimension $n+1$, with $n\geq3$ and Newton's constant set to one, it holds that
\begin{equation}
 H_{\rm rel}(X)=-\sum_a\Kom_g(S_a,X)
 -\frac{\Lambda}{4\pi(n-1)}V_{\rm rel}(X)
 \,.
 \label{eq:smarr}
\end{equation}
Here $H_{\rm rel}$ is the relative Hamiltonian of Ref.~\cite{ChW}, 
which coincides with the difference of holographic charges \cite{BK,deHaro}
 of the metrics under consideration, 
the $S_a$ are inner boundary components, and $V_{\rm rel}$ is a relative flux of the spacetime volume form defined using matched Fefferman--Graham cutoffs, see {\eqref{eq:volume}} below.
If the $S_a$ are sections of future Killing horizons generated by $X$, with the hypersurface on the exterior side and $X$ future directed, this becomes
\begin{equation}
 H_{\rm rel}(X)=\frac{1}{8\pi}\sum_a\kappa_a A_a
 -\frac{\Lambda}{4\pi(n-1)}V_{\rm rel}(X)
 \,.
 \label{eq:horizon}
\end{equation}
 {Here $\kappa_a$ and $A_a$ are the respective surface gravities and areas.}

Large families of static and stationary solutions with
nontrivial conformal geometry at infinity, both with
and without black holes, are known to exist
~\cite{ACD,ChDStationary,CDKBlackHoles,HST}.
Our identities apply to the vacuum solutions in
these families for each pair of solutions
with the same conformal boundary data and
Killing symmetry.

Unlike the construction using Killing potentials~\cite{KRT,CGKP}, we use a direct subtraction of Komar identities, as in the Noether-identity approach with an AdS reference in Ref.~\cite{JV}.
It is essential here that the trace-free difference  \eqref{eq:trace} below of the order-$n$ Fefferman--Graham coefficients  {simultaneously controls both} the convergence  of the relative volume and the vanishing of the Hamiltonian boundary correction.
This allows the metrics to have a general common conformal boundary 
rather than being restricted to asymptotically AdS configurations,  {as in the previously mentioned treatments}.

It should be mentioned that an alternative derivation of \eqref{eq:horizon}  can be obtained from the first law and scaling. The justification of that last approach requires considerably more work than the direct approach presented here.

\medskip

\emph{Derivation.---} Let $g$ and $\bar g$ be vacuum Einstein metrics 
with $\Lambda<0$ sharing the same conformal boundary. It is convenient to use a common Fefferman--Graham description near conformal infinity,
\begin{align}
 g&=\frac{\ell^2}{x^2}(dx^2+\gamma_{AB}dy^A dy^B)
 \, ,\label{eq:fg}\\
 \bar g&=\frac{\ell^2}{x^2}(dx^2+\bar\gamma_{AB}dy^A dy^B)
 \, ,\qquad \ell^2=-\frac{n(n-1)}{2\Lambda}
 \,,
\end{align}
with
$$
\gamma_{AB}|_{x=0} = \bar \gamma_{AB}|_{x=0} =:\mathring \gamma_{AB}
\,.
$$
The Killing vectors $X$ and $\bar X$, which  extend polyhomogeneously  to conformal infinity $\{x=0\}$ (see \eqref{13XII26.1} below), are assumed to   have the same restriction to  conformal infinity.
The spacelike hypersurfaces $\mathscr S$ and $\bar{\mathscr S}$ coincide near $\{x=0\}$, meet conformal infinity smoothly in compact cuts, and their truncations at $x=\epsilon$ are compact.
The inner boundary of $\mathscr S$ consists of smooth compact components $S_a$; initially we assume that the reference hypersurface has no inner boundary.

Write $\boldsymbol\epsilon_g$ for the oriented metric volume form and define
\begin{equation}
 V_{\rm rel}(X)=\lim_{\epsilon\to0}\left(
 \int_{\mathscr S_\epsilon}X\lrcorner\boldsymbol\epsilon_g
 -\int_{\bar{\mathscr S}_\epsilon}\bar X\lrcorner\boldsymbol\epsilon_{\bar g}\right)
 \,.
 \label{eq:volume}
\end{equation}
The relative volume $V_{\rm rel}(X)$ is a geometric
invariant, independent of the choice of Fefferman--Graham
coordinates: This follows from the usual arguments~\cite{Graham},
or directly from \eqref{eq:smarr}.

The Einstein expansions~\cite{Graham,FG,deHaro} agree below order $n$, including the logarithmic coefficient at order $n$, and we can write
\begin{equation}
 \gamma_{AB}-\bar\gamma_{AB}=x^nh_{AB}+O(x^{n+\alpha})
 \, ,\quad \mathring\gamma^{AB}h_{AB}=0
 \,,
 \label{eq:trace}
\end{equation}
for some tensor $h_{AB}$ on the conformal boundary.
Here $0<\alpha<1$ may be decreased to absorb logarithms, and remainder estimates include the corresponding differentiated estimates.
It follows that
\begin{align}
 \sqrt{|\det\gamma|}-\sqrt{|\det\bar\gamma|}&=O(x^{n+\alpha})
 \, ,
  \label{12XI26.p1a}
\\
 \sqrt{|\det g|}-\sqrt{|\det\bar g|}&=O(x^{-1+\alpha})
 \,.
  \label{12XI26.p1}
\end{align}
The $xx$ and $xA$ Killing equations give
\begin{equation}
 X^x=x\psi\,,\qquad
 \partial_x X^A=-x\gamma^{AB}\partial_B\psi
 \label{13XII26.1}
\end{equation}
for some function $\psi$,
where $\mathcal L_{\mathring X}\mathring\gamma=2\psi\mathring\gamma$, and likewise for $\bar X$ with the same $\psi$.
By \eqref{eq:trace}, integration from $x=0$ gives
\begin{equation*}
 X^x-\bar X^x=0\,,\qquad X^A-\bar X^A=O(x^{n+2})\,.
\end{equation*}
The difference
$X\lrcorner\boldsymbol\epsilon_g
-\bar X\lrcorner\boldsymbol\epsilon_{\bar g}$ is therefore integrable
near $\{x=0\}$, proving existence of \eqref{eq:volume}. 

With signature $(-,+,\ldots,+)$ and curvature convention $[\nabla_\mu,\nabla_\nu]V^\rho=R^\rho{}_{\sigma\mu\nu}V^\sigma$, we define
\begin{equation}
 \Kom_g(S,X)=-\frac{1}{16\pi}\int_S\nabla^{[\mu}X^{\nu]}d\sigma_{\mu\nu}
 \, ,
\end{equation}
where $d\sigma_{\mu\nu}=\partial_\nu\lrcorner\partial_\mu\lrcorner\boldsymbol\epsilon_g$ and antisymmetrisation includes $1/2$.
Hypersurfaces are oriented by their future normal, and their boundaries by the outward orientation.
The Killing identity $\nabla_\mu\nabla^{[\mu}X^{\nu]}=-2\Lambda X^\nu/(n-1)$ and Stokes' theorem yield, upon subtracting the reference identity,
\begin{align}
 &\Kom_g(C_\epsilon,X)-\Kom_{\bar g}(C_\epsilon,\bar X)
 \nonumber\\
 &\quad=-\sum_a\Kom_g(S_a,X)
 -\frac{\Lambda}{4\pi(n-1)}V_{{\rm rel},\epsilon}(X)
 \, ,\label{eq:sub}
\end{align}
where $C_\epsilon$ is the outer cut and $V_{{\rm rel},\epsilon}$ is the truncated difference in \eqref{eq:volume}. 
It remains to identify the limit of the left-hand side with the relative Hamiltonian.

In the analysis of Ref.~\cite{ChW} the relative Hamiltonian is the limit of the Komar difference  {with the same vector field in both Komar integrals} plus the connection correction
\begin{equation}
 \frac{1}{16\pi}\int_{C_\epsilon}g^{\beta\gamma}X^{[\mu}
 \Delta A^{\nu]}_{\beta\gamma}d\sigma_{\mu\nu}
 \, ,\label{eq:corr}
\end{equation}
where $\Delta\Gamma=\Gamma(g)-\Gamma(\bar g)$ and
\begin{equation}
 \Delta A^\nu_{\beta\gamma}=\Delta\Gamma^\nu_{\beta\gamma}
 -\tfrac12(\delta^\nu_\beta\Delta\Gamma^\rho_{\gamma\rho}
 +\delta^\nu_\gamma\Delta\Gamma^\rho_{\beta\rho})
 \,.
\end{equation}
From \eqref{eq:fg} and \eqref{eq:trace} we have
\begin{align}
 \Delta\Gamma^x_{AB}&=-\tfrac{n-2}{2}x^{n-1}h_{AB}
 +O(x^{n-1+\alpha})\,,\\
 \Delta\Gamma^\rho_{x\rho}&=O(x^{n-1+\alpha})\,,\\
 \Delta\Gamma^A_{BC}&=O(x^n)\,,\quad
 \Delta\Gamma^\rho_{B\rho}=O(x^n)\,.
\end{align}
In particular the trace of the leading term of $\Delta\Gamma^x_{AB}$ vanishes.
Since $g^{xA}=0$, $g^{xx}=x^2/\ell^2$, $g^{AB}=x^2\gamma^{AB}/\ell^2$, and $\Delta\Gamma^\nu_{xx}=0$, the density $Q^\nu:=\sqrt{|\det g|}g^{\beta\gamma}\Delta A^\nu_{\beta\gamma}$ satisfies
\begin{align}
 Q^x&=\sqrt{|\det g|}(g^{AB}\Delta\Gamma^x_{AB}
 -g^{xx}\Delta\Gamma^\rho_{x\rho})=O(x^\alpha)\,,\\
 Q^A&=\sqrt{|\det g|}(g^{BC}\Delta\Gamma^A_{BC}
 -g^{AB}\Delta\Gamma^\rho_{B\rho})=O(x)\,.
\end{align}
{Recall that $X^x=O(x)$ and $X^A=O(1)$.}
Hence $X^{[x}Q^{A]}=O(x^2)+O(x^\alpha)$ and $X^{[A}Q^{B]}=O(x)$.
All coordinate coefficients of the differential form in \eqref{eq:corr} tend to zero.
Smooth convergence to a compact cut thus makes the correction vanish, including for cuts not given by constant boundary time.

It remains to justify replacing $X$ by $\bar X$ in the reference Komar integral.
Set $W=X-\bar X$.
The differentiated estimates above give $\bar\nabla W=O(x^{n+1})$ in coordinate components.
Raising an index and multiplying by the metric volume density gives
\begin{equation*}
 \sqrt{|\det\bar g|}\,\bar\nabla^{[\mu}W^{\nu]}=O(x^2)\,.
\end{equation*}
Thus the replacement does not affect the limit.
The asymptotic generator is admissible for the relative Hamiltonian by Section~5 of Ref.~\cite{ChW}.

We have thus shown that we can take the limit in \eqref{eq:sub}, which establishes \eqref{eq:smarr}.

If the reference hypersurface $\bar{\mathscr S}$ has inner boundary components $\bar S_b$, the reference Komar identity also contains their Komar integrals, and \eqref{eq:smarr} is replaced by
\begin{align}
    H_{\rm rel}(X)={}&-\sum_a\Kom_g(S_a,X)+\sum_b\Kom_{\bar g}(\bar S_b,\bar X)
    \nonumber
\\
    &-\frac{\Lambda}{4\pi(n-1)}V_{\rm rel}(X)
        \,.
    \label{eq:smarr-ref}
\end{align}

For a section $S_a$ of a Killing horizon generated by $X$, or for a bifurcation surface of a Killing horizon, the usual calculation gives 
$$\Kom_g(S_a,X)=-\kappa_a A_a/(8\pi)
 \,.
$$
This proves \eqref{eq:horizon}.

In the stationary case, denote by $K$ the Killing vector $X$ entering \eqref{eq:smarr}, and by $X_a$ the generator of the $a$-th horizon. They are related by~\cite{HIW,HI,ChDegenerate}
$$
 {X_a=K+\sum_i\Omega_{ai}\Phi_{ai}}
$$
{on the $a$-th component of the horizon, where the $\Phi_{ai}$'s are Killing vectors of the horizon geometry with $2\pi$-periodic orbits. Moreover all derivatives of $X_a$ and $\Phi_{ai}$ satisfy the differentiated spacetime Killing equations on the horizon.  Linearity gives
\begin{equation}
 {-\Kom_g(S_a,K)=\frac{\kappa(X_a)A_a}{8\pi}
 +\sum_i\Omega_{ai}J_{ai}}
 \,,
\end{equation}
where 
$$
 {J_{ai}=\Kom_g(S_a,\Phi_{ai})}
 \,,
$$
and where {$\kappa(X_a)$ is {the surface gravity of} $X_a$}.
 The plus sign in the definition of $J_{ai}$ reflects the inner-boundary orientation of $S_a$. 
We emphasise that these equations only need 
{$X_a$ and $\Phi_{ai}$} together with their first derivatives on the horizon, regardless of whether or not these vector fields can be extended to Killing vectors of the spacetime %
\footnote{Extendability to a spacetime Killing vector is the case for analytic metrics.  We emphasise that analyticity is neither needed nor assumed here.}.

\medskip

\textit{Normalisation and free energy.---} 
There are various ambiguities in a definition of mass, usually associated with timelike Killing vectors:
the choice of  a timelike Killing vector if there is more than one; and  its scale even if there is only one.

In the case of multiple Killing vectors, the ambiguity becomes irrelevant by viewing $ H_{\rm rel}$ as a functional on the space of Killing vectors (often called a momentum map). 

For a single nondegenerate horizon generated by a Killing vector $X$, compared to a horizonless solution, the choice of scale can be addressed as follows:  Set 
$$
\mbox{$T=\kappa/(2\pi)$ and $S=A/4$.}
$$
The relative free-energy functional 
$$
 \mathcal G=H_{\rm rel}(X)-TS
 $$
then satisfies
\begin{equation}
 \frac{\mathcal G}{T}=-\frac{\Lambda}{4\pi(n-1)}
 \frac{V_{\rm rel}(X)}{T}
 \,.
 \label{eq:free}
\end{equation}
Both sides are independent of a constant positive
rescaling of $X$, and of its decomposition into
stationary and rotational Killing vectors.

Recall that we assumed so far that the reference configuration has no inner boundary;
if it has a Killing horizon, the corresponding entropy
contribution has to be taken into account in the definition of
$\mathcal G$.

The identification of $\mathcal G/T$ with the relative
Euclidean action provides a geometric approach to transitions
of Hawking--Page type~\cite{HP}, as the sign of the relative
volume determines the preferred saddle for matching
thermodynamic boundary data.
For static metrics this identification can be established
as follows: Suppose that $X$ and $\bar X$ are the static Killing vectors,
that the two metrics admit smooth Euclidean sections with
the same period $\beta=1/T$, and that the Euclidean conformal
boundary data agree, including the periodic identification.
We assume that the static slices used in \eqref{eq:volume}
generate the Euclidean sections under the time-circle action
and that there are no additional Euclidean boundary components
\footnote{
These conditions allow distinct metrics:
in four spacetime dimensions, spherical
Birmingham--Kottler black holes with e.g.\
$r_h=\ell$ and $r_h=\ell/3$, where  \(\ell\) is the AdS length, have the same
conformal boundary and temperature,
but different Euclidean actions.}.
The relative Euclidean action, with
$I_{\rm rel}=I(g_E)-I(\bar g_E)$, is calculated from
\begin{align}
 I_\epsilon(g_E)={}&-\frac{1}{16\pi}
 \int_{\mathscr M_\epsilon}(R-2\Lambda)\,d\mu_{g_E}
 \nonumber\\
 &-\frac{1}{8\pi}\int_{\partial\mathscr M_\epsilon}H\,d\mu_q
 +I_{{\rm ct},\epsilon}(q)
 \,,
 \label{12XII26.action}
\end{align}
where $q$ is the induced metric at the cutoff, $H$ its outward mean curvature, and $I_{{\rm ct},\epsilon}$ denotes the usual local intrinsic counterterms, with the same formulae for both metrics.
The Einstein equations give $R-2\Lambda=4\Lambda/(n-1)$, while integration over the Euclidean time circle gives
\begin{equation}
 \lim_{\epsilon\to0}\big(\operatorname{Vol}(\mathscr M_\epsilon)
 -\operatorname{Vol}(\bar{\mathscr M}_\epsilon)\big)
 =\beta V_{\rm rel}(X)
 \,,
 \label{12XII26.euclvol}
\end{equation}
where the volumes on the left are Euclidean.
In Fefferman--Graham coordinates the outward unit normal is $-(x/\ell)\partial_x$, and
\begin{equation}
 H=\frac{n}{\ell}-\frac{x}{2\ell}\gamma^{AB}\partial_x\gamma_{AB}
 \,.
 \label{12XII26.mean}
\end{equation}
Here $\gamma$ denotes the Euclidean continuation of the tangential metric. Similarly for $\bar\gamma$.
The trace cancellation in \eqref{eq:trace} gives $H-\bar H=O(x^{n+\alpha})$ and, by \eqref{12XI26.p1a} applied to the tangential determinants, the difference of the mean-curvature densities is $O(x^\alpha)$.
The relative Gibbons--Hawking term thus vanishes in the limit.
The difference of the leading volume counterterms vanishes for the same reason, while the intrinsic curvature counterterms carry additional positive powers of $x$ (possibly multiplied by logarithms), so their differences vanish as well.
Smooth Euclidean bolts do not contribute separate boundary terms.
Consequently only the relative bulk term survives, giving
\begin{equation}
 I_{\rm rel}=-\frac{\Lambda}{4\pi(n-1)}
 \frac{V_{\rm rel}(X)}{T}=\frac{\mathcal G}{T}
 \,.
 \label{12XII26.actionrel}
\end{equation}
For such static configurations with matched boundary data the sign of the relative volume therefore determines which of the two Euclidean actions is smaller.

For general stationary metrics an analogous argument would require a suitable Euclidean or complex continuation. 

\medskip

\emph{Examples.---}
As an illustration, let $g$ be a Birmingham--Kottler metric with a compact Einstein base $(\mathcal N,h_k)$, where $\operatorname{Ric}(h_k)=(n-2)k\,h_k$ and $k\in\{1,0,-1\}$:

\begin{equation}
 g=-f\,dt^2+f^{-1}dr^2+r^2h_k
 \,.
\end{equation}
where
\begin{equation}
 f=k+\frac{r^2}{\ell^2}-\frac{2\mu}{r^{n-2}}
 \,.
\end{equation}
Let $K=\partial_t$, and let $\bar g$ be the corresponding BK metric with mass parameter $\mu_0$.
The Fefferman--Graham coordinate $x$ is defined by
\begin{equation}
 x\partial_x r=-\ell\sqrt{f}
 \,,\quad \lim_{x\to0^+}xr=\ell
 \,.
\end{equation}
Integrating, one concludes that
\begin{equation}
 \lim_{x\to0^+}\left(r_g(x)^n-r_{\bar g}(x)^n\right)
 =(\mu-\mu_0)\ell^2
 \,.
 \label{11XII26.p5}
\end{equation}
Writing $v=\operatorname{Vol}(h_k)$, $r_h$ for the horizon radius, and $r_0$ for the lower radial endpoint of the reference slice, direct integration yields
\begin{equation}
 V_{\rm rel}(K)=-\frac{v}{2n}
 \left[
 r_h^{n-2}(r_h^2-k\ell^2)
 -r_0^{n-2}(r_0^2-k\ell^2)
 \right]
 \,.
\end{equation}
For the round $k=1$ case with $\mu_0=r_0=0$, the volume vanishes at $r_h=\ell$, the Hawking--Page transition. For $\mu_0=0$, the reference has a cusp end at $r_0=0$ if $k=0$, and a horizon at $r_0=\ell$ if $k=-1$, whose Komar term must be retained.

Another example is provided by the Horowitz--Myers soliton~\cite{HM},
taken as $g$, with a toroidal Birmingham--Kottler metric
of parameter $m_0\geq0$ as $\bar g$.
Let $r_s$ be the radius of the smooth soliton cap,
$q_s=r_s^n$, $q_0=2m_0\ell^2$, $r_0=q_0^{1/n}$,
and $w$ the coordinate
volume of the spatial boundary torus.
Matching Fefferman--Graham cutoffs gives
\begin{equation}
 \begin{aligned}
 V_{\rm rel}(K)&=\frac{w}{2n\ell^{n-1}}(q_0-q_s)
 \, ,\\
 H_{\rm rel}(K)&=-\frac{w}{16\pi\ell^{n+1}}
 \big(q_s+(n-1)q_0\big)
 \, ,
 \end{aligned}
 \label{eq:hm-example}
\end{equation}
For $m_0=0$, the noncompact reference end at $r=0$
has vanishing limiting Komar and volume contributions;
this recovers the negative soliton energy.
For $m_0>0$, the reference horizon contributes
$-\kappa_0A_0/(8\pi)$ to the relative Smarr identity.
For smooth Euclidean fillings with common period $\beta$,
\begin{equation}
 I_s-I_0=\frac{\beta w}{16\pi\ell^{n+1}}(q_0-q_s)
 \, .
 \label{eq:hm-action-example}
\end{equation}
Smoothness fixes $\beta=4\pi\ell^2/(nr_0)$ and the period
$L=4\pi\ell^2/(nr_s)$ of the spatial circle closing off
in the soliton.
The actions agree when $r_0=r_s$, or $\beta=L$,
recovering the transition of~\cite{SSW}. 
 
For four-dimensional Kerr--AdS, with $K$ nonrotating at infinity,
$X=K+\Omega_H\Phi$ the horizon generator, and pure AdS reference,
(\ref{eq:horizon}) together with the standard charges~\cite{GPP}
gives
\begin{equation}
 V_{\rm rel}(X)=
 \frac{2\pi(r_+^2+a^2)(\ell^2-r_+^2)}{3\Xi r_+}
 \,,\qquad \Xi=1-\frac{a^2}{\ell^2}
 \,,
 \label{12XII26.kerrvolume}
\end{equation}
in agreement with a direct evaluation. 
Thus $V_{\rm rel}(X)=0$ for $r_+=\ell$, independently of the
rotation parameter $|a|<\ell$, where the grand canonical
free energy vanishes.

\medskip

\emph{Response functions and further applications.---}
Consider a smooth family with $X$, $\Lambda$,
the reference metric and boundary representative fixed,
in which $X$ generates a single horizon. 
 For rotating black holes this fixes the angular velocities
$\Omega_i$, not the angular momenta $J_i$. 
Under the usual regularity and boundary hypotheses for the Hamiltonian first law~\cite{IW,HIM}, one has
$$
 \partial_T H_{\rm rel}=T\partial_T S
 \,,
$$
with temperature a smooth local parameter, and other parameters held fixed.
Differentiating \eqref{eq:horizon} and cancelling the entropy derivative gives
\begin{equation}
 \frac{\partial V_{\rm rel}}{\partial\kappa}=-\frac{\ell^2}{n}A
 \,.
 \label{eq:response}
\end{equation}
More generally, let $X=K+\sum_i\Omega_i\Phi_i$ vary along a
family, while $K$, $\Phi_i$, $\Lambda$ and the reference metric
are fixed. Set $M=H_{\rm rel}(K)$ and
$J_i=-H_{\rm rel}(\Phi_i)$. Using the rotating first law  at fixed $\Lambda$,
$$
 \delta M=(\kappa/8\pi)\delta A+\sum_i\Omega_i\delta J_i
 \,,
$$
and $H_{\rm rel}(X)=M-\sum_i\Omega_iJ_i$ in
\eqref{eq:horizon} gives
\begin{equation}
 \delta V_{\rm rel}(X)=-\frac{\ell^2}{n}
 \left(A\,\delta\kappa+8\pi\sum_iJ_i\,\delta\Omega_i\right)
 \,.
 \label{12XII26.rotresponse}
\end{equation}
Consequently, when $\kappa$ and the other angular velocities
are fixed, 
$$
 \partial_{\Omega_i}V_{\rm rel}=-8\pi\ell^2J_i/n
  \,.
$$
The remaining independent parameters are held fixed.

 At fixed angular velocities, the heat capacity along
this family is 
\begin{equation}
 C=T\frac{\partial S}{\partial T}
 =\frac{\kappa}{4}\frac{\partial A}{\partial\kappa}
 =-\frac{n\kappa}{4\ell^2}
 \frac{\partial^2 V_{\rm rel}}{\partial\kappa^2}
 \,.
\end{equation}
\rule{0pt}{15pt}For positive surface gravity, the sign of $C$ is determined by the convexity of the relative volume.
For two horizonless solutions, a relative positive energy inequality would imply $V_{\rm rel}(X)\geq0$; an independent inequality of the opposite sign, together with positive energy rigidity, would imply uniqueness.
The required sign inequalities remain to be established for general boundary geometries.

Variations of the cosmological constant provide a further interpretation of the relative volume.
The thermodynamic volume $ V_{\rm th}$ of Kastor, Ray and
Traschen~\cite{KRT} for a Birmingham--Kottler black hole is
\begin{equation}
 V_{\rm th}:=\left.\frac{\partial M}{\partial P}\right|_S
 =\frac{v}{n}r_h^n
 \,,\qquad P=-\frac{\Lambda}{8\pi}
 \,.
\end{equation}
Combining the extended Smarr relation of~\cite{KRT} with \eqref{eq:smarr}, and accounting for the normalisation \(K=\ell^{-1}K_0\), gives 
\begin{equation}
 V_{\rm th}(g)-V_{\rm th}(\bar g)
 =-V_{\rm rel}(K)- \frac{4 \pi H_{\rm rel}(K)}{\Lambda}
 \,.
 \label{eq:volume-relation}
\end{equation}
The correction term arises from the variation
of $K$ when $\Lambda$ varies, with $K_0$ fixed.

Finally, \eqref{eq:smarr} supplies a global check on numerical constructions by comparing independently calculated charges, inner boundary integrals and relative volumes.

\medskip
\begin{acknowledgments}
{\noindent\sc Acknowledgements:}
AI was used for mathematical discussion, literature searches, and drafting and editing the manuscript.
\end{acknowledgments}
\bibliography{relative_smarr}
\end{document}